%% file: main.tex
\documentclass{article}

\input{src/preamble}

\begin{document}

\twocolumn[
\preprinttitle{Fast and Accurate 2:4 Pruning\\with Per-Block Column Permutations}

\begin{preprintauthorlist}
\preprintauthor{Zitong Li}{uci}
\preprintauthor{Zijun Sun}{uci}
\preprintauthor{Yanning Shen}{uci}
\preprintauthor{Aparna Chandramowlishwaran}{uci}
\end{preprintauthorlist}

\preprintaffiliation{uci}{University of California, Irvine, Irvine, California, USA}
\preprintcorrespondingauthor{Aparna Chandramowlishwaran}{amowli@uci.edu}

\preprintkeywords{Sparsity, N:M, Pruning, Large Language Models, GPU Kernels, Sparse Tensor Core, Inference optimization}

\vskip 0.3in

\begin{abstract}
Semi-structured 2:4 sparsity is the only weight-sparsity pattern that GPUs accelerate across both prefill and decoding, but pruning a large language model to 2:4 loses far more accuracy than 50\% unstructured pruning.
This loss comes from collisions where multiple important weights fall into the same group of four.
Existing channel-permutation methods reduce these collisions, but they share a single permutation across the entire weight matrix.
We introduce \textbf{block-permuted 2:4} (\method{}), which divides each weight matrix into blocks of $H = 64$ rows and gives every block its own column permutation.
Standard 2:4 kernels cannot apply a different permutation to each block of rows and applying the permutations outside the kernel adds runtime overhead, so we co-design the \method{} format with custom sparse tensor core kernels for Ampere and Blackwell GPUs that eliminate most of this overhead.
On Llama-2-7B and Llama-3.1-8B, training-free \method{} achieves lower perplexity and higher zero-shot accuracy than every training-free 2:4 method and learned per-matrix permutation, lowering Llama-2-7B WikiText-2 perplexity from 9.9--12.1 to 7.9 compared with 6.8 for unstructured pruning.
Its advantage over per-matrix permutations persists through 200M tokens of recovery fine-tuning, and within 10M tokens it surpasses MaskLLM's learned mask.
End to end on Llama-2-7B, our fp16 kernels run prefill from 2048 tokens at 95--98\% of NVIDIA cuSPARSELt's speed (1.30--1.39$\times$ faster than dense) and decode at 0.94--1.08$\times$ cuSPARSELt (1.27--1.59$\times$ faster than dense), while our fp8 kernels on Blackwell match or exceed cuSPARSELt.
\end{abstract}
]

\printAffiliationsAndNotice{}

\input{src/intro}
\input{src/background}
\input{src/format}

\input{src/kernel}
\input{src/results}

\section{Limitations and Conclusion}
\label{sec:limitations}

\textbf{Limitations.} Our current implementation leaves two hardware extensions open. First, we did not implement 4-bit kernels. Running 4-bit weights and activations (W4A4) on sparse tensor cores would require searching and pruning column pairs to match the pairwise 4:8 layout of 4-bit sparse MMAs, and potentially restricting activation block scales to 64-channel slices so that all row blocks in a tile share the same scale groups. Second, we have not implemented kernels for data-center Hopper and Blackwell GPUs, whose warpgroup MMAs (\texttt{wgmma} and \texttt{tcgen05}) read activations directly from shared memory through descriptors rather than \texttt{ldmatrix} and would therefore need another mechanism, such as gathering while copying into shared memory, to apply per-block permutations.
Because of our compute budget, we evaluate two 7--8B models by perplexity and four zero-shot tasks. Larger models and generative tasks are left to future work.

\textbf{Conclusion.} In this paper, we show that most of 2:4's accuracy loss comes from forcing all rows of a weight matrix to share one grouping of
columns. Giving each block of 64 rows its own column permutation, confined to slices of 64 input channels, recovers most of that loss without training. On Llama-2-7B and Llama-3.1-8B, \method{} achieves lower perplexity than every training-free 2:4 method and learned per-matrix permutations.
Its advantage holds under recovery fine-tuning, where it also surpasses MaskLLM's learned mask, and under 8-bit quantization. 
We also implement a custom CUDA kernel that runs within a few percent of cuSPARSELt's optimized kernel for 2:4 SpMM on long prompts and decoding. 

\clearpage

\input{main.bbl}
\clearpage
\appendix
\numberwithin{figure}{section}
\numberwithin{table}{section}
\numberwithin{equation}{section}
\input{src/appendix}

\end{document}

%% file: src/preamble.tex
\usepackage{microtype}
\usepackage{graphicx}
\usepackage{booktabs}
\usepackage{xcolor}
\usepackage{float}
\usepackage{hyperref}
\usepackage{preprint}
\usepackage{amsmath,amssymb}
\usepackage{array}
\usepackage{multirow}
\usepackage{enumitem}
\usepackage[capitalize,noabbrev]{cleveref}
\usepackage{etoolbox}

\newcommand{\method}{BP24}
\newcommand{\Method}{BP24}

\newcommand{\rrow}{R_{\mathrm{row}}}
\newcommand{\sobs}{S^{\mathrm{OBS}}}
\setlist[itemize]{itemsep=1pt, topsep=3pt, leftmargin=*}

\makeatletter
\def\pp@figtype{figure}
\patchcmd{\@makecaption}{\vskip 10pt}{\vskip\ifx\@captype\pp@figtype 0pt\else 10pt\fi}{}
  {\PackageWarning{preamble}{could not shorten the space above figure captions}}
\makeatother
\preprinttitlerunning{Fast and Accurate 2:4 Pruning with Per-Block Column Permutations}

%% file: src/intro.tex
\section{Introduction}
\label{sec:intro}

\begin{figure*}[t]
\centering
\includegraphics[width=\textwidth]{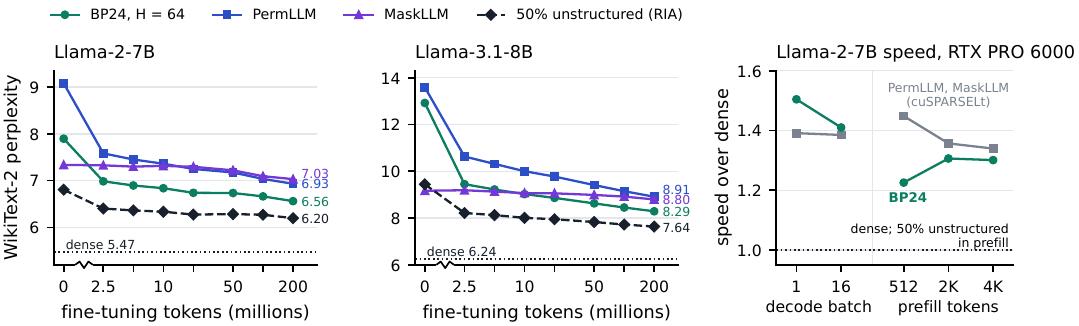}
\caption{From 10M fine-tuning tokens onward, block-permuted 2:4 (\method{}, $H = 64$) achieves the lowest WikiText-2 perplexity among all 2:4
  methods on both models (\textbf{left and middle}, with 0 tokens denoting one-shot pruning), while our custom CUDA kernels reach
  96--97\% of cuSPARSELt's prefill speed from 2048 tokens and are faster in decode (\textbf{right}). Standard 2:4 masks (PermLLM and
  MaskLLM) run with cuSPARSELt's fastest plan per shape, and 50\% unstructured pruning runs at dense speed.}
\label{fig:teaser}
\end{figure*}

One-shot weight pruning reduces the inference cost of large language models (LLMs) using only a small set of calibration sequences and no retraining~\citep{frantar2023sparsegpt,sun2024wanda,zhang2024ria}. Existing methods face a trade-off between model accuracy and hardware speedup. \emph{Unstructured} pruning can remove any weight and preserve perplexity compared to the dense model. However, because tensor cores operate on dense tiles, unstructured sparsity yields no speedup in prefill and only modest gains in single-batch decoding~\citep{xia2024flashllm,fan2025spinfer,macko2025macko}. For acceleration in both phases, GPUs provide sparse tensor cores for \emph{2:4 sparsity}, which allows at most two non-zero weights in every  group of four consecutive weights in a row~\citep{mishra2021accelerating}. With NVIDIA's cuSPARSELt library, Llama-2-7B pruned to 2:4 runs prefill 1.3--1.5$\times$ faster than dense, but loses much more accuracy than unstructured sparsity at the same 50\% sparsity~\citep{sun2024wanda,frantar2023sparsegpt,meng2024alps}.

This accuracy loss comes from collisions where three or four important weights fall into the same group of four columns and at least one must be pruned. Prior work reduces these collisions by permuting the columns of a weight matrix to spread important weights across different groups~\citep{pool2021channel,zhang2024ria,zou2025permllm,li2026learnableperm,tyagi2025shufflesparse}. These methods can fold the permutation into the preceding layer offline, avoiding runtime overhead. 
However, one permutation must serve thousands of rows.
On Llama-2-7B, even PermLLM, which learns the permutation over 10 A100-hours, reaches only 9.08 perplexity, compared to unstructured pruning's 6.81. 
When every row instead has its own permutation, 2:4 pruning closes over 90\% of its gap to unstructured pruning on both models we test (Section~\ref{sec:format}).
Methods that learn the 2:4 mask directly, such as MaskLLM~\citep{fang2024maskllm}, require over a thousand GPU-hours of training and improve little under recovery fine-tuning.

We propose \emph{block-permuted 2:4} (\method{}) sparsity, which divides each weight matrix into blocks of $H$ consecutive rows and gives every row block its own column permutation. 
With $H = 64$, each permutation serves 64 rows instead of thousands, so fewer important weights collide.
With a training-free permutation search and pruning metric on calibration data, replacing one permutation per matrix to one per 64-row block lowers Llama-2-7B perplexity from 9.5 to 7.9.

Giving each block a different permutation breaks compatibility with cuSPARSELt's 2:4 kernel, and permuting the input activations separately for each block in global memory would add significant overhead. 
Our key observation is that a sparse tensor core kernel already loads activations into shared memory one slice of 64 input channels at a time. If each block's permutation moves columns only within such a slice, all row blocks processed together need the same activations, only in a different order. The kernel therefore loads each activation slice once and applies each block's permutation through the shared-memory addresses it reads from. These permuted reads cause shared-memory bank conflicts, which we remove with a bank mapping computed offline. 
We co-design the \method{} format and these sparse matrix-matrix multiplication (SpMM) kernels for Ampere and Blackwell GPUs (\cref{sec:kernel}). 

On both Llama-2-7B and Llama-3.1-8B, \method{} needs no training and achieves lower perplexity and higher zero-shot accuracy than every training-free 2:4 baseline. Its advantage over per-matrix permutations persists through 200M tokens of recovery fine-tuning, and within 10M tokens it surpasses MaskLLM's learned mask (\cref{fig:teaser}). On an NVIDIA A30 (Ampere) and an RTX PRO 6000 (Blackwell), our kernels run end-to-end Llama-2-7B prefill at 95--98\% of cuSPARSELt's speed on prompts of 2048 tokens or more (1.30--1.39$\times$ faster than dense) and match or exceed cuSPARSELt in single-batch decoding and fp8.

\textbf{Contributions.}
\begin{itemize}
  \item We show that most of the accuracy gap between unstructured and 2:4 pruning comes from column groups shared by all rows, and introduce \textbf{\method{}}, which gives each block of rows its own column permutation within the slice a sparse tensor core reads per step (\cref{sec:format}).
  \item We design a \textbf{sparse tensor core kernel} that serves all block permutations from one activation tile, with an offline bank mapping that removes the resulting shared-memory conflicts, preserving most of cuSPARSELt's speedup over dense (\cref{sec:kernel}).
  \item We present a \textbf{training-free method} for finding the permutations and kept weights, and show that the format's advantage holds against training-free and learned 2:4 methods, under recovery fine-tuning, and with fp8 quantization (\cref{sec:method,sec:eval}).
\end{itemize}

%% file: src/background.tex
\section{Background and Related Work}
\label{sec:background}

\subsection{2:4 Sparse Tensor Cores}
\label{sec:bg-sptc}
A linear layer computes
$Y = WX$, where $W \in \mathbb{R}^{M \times K}$ holds the weights and $X \in \mathbb{R}^{K \times N}$ the activations
of $N$ tokens. $W$ is 2:4 sparse if every group of four consecutive weights in a row has at most two non-zeros.
Since Ampere, NVIDIA GPUs support multiplying such matrices on sparse tensor cores with the \texttt{mma.sp} instruction. 
The two kept weights of each group are stored with a 2-bit index per value that records
its position in the group (the \emph{metadata}). The instruction skips the pruned half and runs at up to twice the math throughput of its dense counterpart~\citep{mishra2021accelerating}. NVIDIA's cuSPARSELt library provides the standard 2:4
kernels.

A common GPU kernel for $Y = WX$ splits $Y$ into output tiles, each computed by one thread block (CTA). Each CTA steps through the $K$ input channels one slice at
a time. At each step it copies the slice's weights and activations from the global memory (DRAM) into shared memory with
asynchronous copies (\texttt{cp.async}), issued one or more steps ahead so that memory access overlaps computation. 

Each CTA consists of \emph{warps} of 32 threads (lanes). Each warp loads its operand \emph{fragments} from shared
memory into registers using the \texttt{ldmatrix.m8n8.x4.b16} instruction, which reads four submatrices, each with eight 16-byte rows. Each lane supplies the shared-memory address of
one row, so a warp can gather any 32 rows of a tile.

With the operands in registers, each warp issues matrix multiply-accumulate (MMA) instructions. In fp16, one
\texttt{mma.sp.m16n8k32} multiplies a $16 \times 32$ tile of $W$ by a $32 \times 8$ tile of $X$. PTX specifies different shapes of MMA instructions for different precisions. In fp8 and INT8, we use \texttt{mma.sp.m16n8k64}.

\subsection{Column Permutations at Inference}
\label{sec:bg-perm}
Permuting the columns of $W$ changes which weights share a group of four but does not change $Y$ if the rows of $X$ are permuted in the same way: $(W\Pi)(\Pi^\top X) = WX$. 
Pool and Yu~\citep{pool2021channel} and PermLLM~\citep{zou2025permllm} use this to apply the permutation offline, by permuting the rows of the previous layer's weights. 
This is not always possible, for example when one layer's output feeds multiple downstream layers that require different permutations. PermLLM then permutes $X$ at runtime with a separate CUDA kernel. 
Neither approach applies when each row block of $W$ has its own permutation, since no single ordering of $X$ serves all blocks. So, the matrix multiplication itself must apply each block's permutation as it reads $X$ (\cref{sec:kernel}). 

Per-block column permutations have appeared in two other settings. Sparse kernels such as VENOM~\citep{castro2023venom}, Jigsaw~\citep{zhang2024jigsaw}, MP-SpMM~\citep{dong2025mpspmm} and InferFast~\citep{shen2026inferfast} permute or index the columns of each row block to fit an existing sparsity pattern onto tensor cores, and then load the matching activation rows by index. VENOM and InferFast do so while copying the activations into shared memory. Gyro-permutation~\citep{yu2024hinmgyro} and FlexHiNM-GP~\citep{yi2026flexhinmgp} use per-tile permutations in hierarchical N:M sparsity at 55\% sparsity or more, with weights trained during pruning. \Method{} instead uses per-block permutations to choose a one-shot, exactly 2:4 mask at 50\% sparsity, and applies them from one shared activation tile.

\subsection{Related Work}
\label{sec:related}
\textbf{One-shot pruning.} One-shot methods score every weight and keep the
highest-scoring weights the sparsity pattern allows. Some also update the kept weights. Wanda~\citep{sun2024wanda}
scores a weight by its magnitude times the norm of its input channel. RIA~\citep{zhang2024ria} adds the weight's
magnitude relative to both the sum of its row and the sum of its column, and multiplies by the square root of
the input norm. SparseGPT \citep{frantar2023sparsegpt} prunes by the Optimal Brain Surgeon (OBS)
saliency~\citep{hassibi1993obs} and updates the remaining weights so that each layer's output stays close to the
dense one; ALPS~\citep{meng2024alps} solves the same layer-wise problem with the alternating direction method of
multipliers (ADMM). \Method{} reuses two of these scores, OBS saliency to search the permutations and a simplified
RIA score to choose the kept weights (\cref{sec:method}).

\textbf{Learned masks, weight transforms, and fine-tuning.} 
MaskLLM~\citep{fang2024maskllm},
ProxSparse~\citep{liu2025proxsparse} and MaskPro~\citep{sun2026maskpro} learn the 2:4 mask with gradient training while keeping the
pretrained weights fixed. ARMOR~\citep{liu2026armor}
wraps the sparse weights in small dense matrices, SLiM~\citep{mozaffari2025slim} adds low-rank adapters, and rotation
methods~\citep{gu2025denoiserotator,chen2025rotpruner} rotate the weights before pruning; all of these add
computation at inference. 
Deployed 2:4 models are usually fine-tuned after pruning to recover accuracy: Sparse Llama
prunes Llama-3.1-8B with SparseGPT and then distills it on 13B tokens~\citep{neuralmagic2024sparsellama}. We
therefore also fine-tune each mask with the same recipe (\cref{sec:eval-ft}).

\textbf{Sparse kernels.} Kernels for unstructured sparsity such as Flash-LLM, SpInfer and
MACKO~\citep{xia2024flashllm,fan2025spinfer,macko2025macko} store only the kept weights, which speeds up
memory-bound decoding but not prefill.

%% file: src/format.tex
\section{Block-Permuted 2:4}
\label{sec:format}

\subsection{The Format}
\label{sec:format-def}
\begin{figure*}[t]
  \centering
  \includegraphics[width=\textwidth]{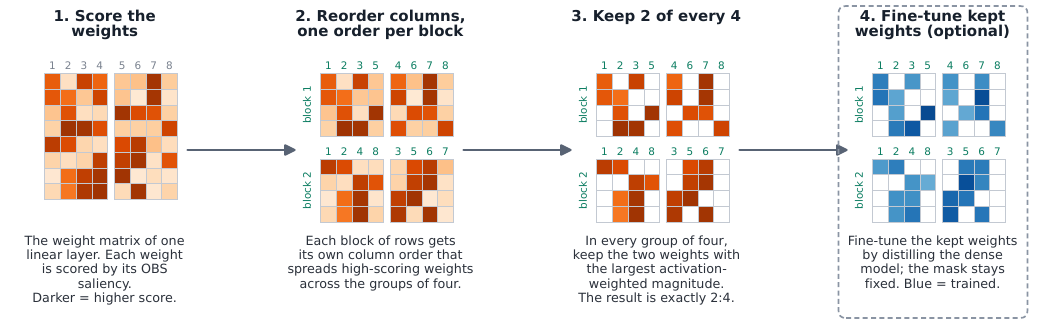}
  \caption{\Method{} on a toy layer ($8 \times 8$ weights, with $H=L=4$. In practice $H=L=64$). The output is
  2:4 weights plus one column permutation per row block.}
  \label{fig:pipeline}
\end{figure*}

We divide a weight matrix $W \in \mathbb{R}^{M \times K}$ into row blocks of $H$ consecutive rows and column slices
of $L$ consecutive input channels. Each row block $b$, with weights $W_b$, has its own column permutation $\Pi_b$, a
permutation matrix that moves columns only within each slice. After pruning, each permuted block $W_b \Pi_b$ is
exactly 2:4 (\cref{fig:pipeline}, step 3). The format has two special cases: with $H = M$, all rows share one
permutation, as in prior channel-permutation methods \citep{pool2021channel,zhang2024ria,zou2025permllm}; with
$H = 1$, every row has its own permutation.

\begin{figure}[t]
  \centering
  \includegraphics[width=\columnwidth]{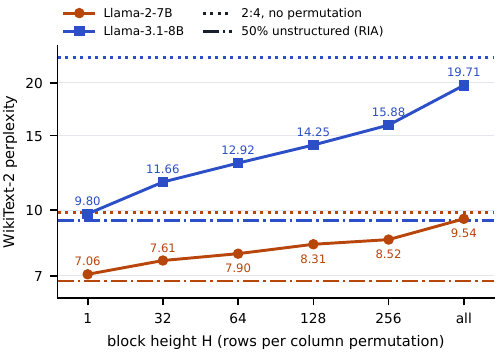}
  \caption{Perplexity against block height $H$ (``all'': one permutation per matrix). Log y axis.}
  \label{fig:height}
\end{figure}

\textbf{Block height.} Smaller blocks give lower perplexity (Figure~\ref{fig:height}). At $H = 1$, where every row has its own permutation, BP24 reaches 7.06 on Llama-2-7B and 9.80 on Llama-3.1-8B. Measured from 2:4 without permutation under the same pruning metric (9.89 and 22.93) to 50\% unstructured pruning (6.81 and 9.44), this closes 92\% and 97\% of the gap. Most of the accuracy lost to 2:4 therefore comes from rows sharing a column grouping. Setting $H$ below 64 increases the kernel's memory-access overhead (Section~\ref{sec:kernel-banks}), so we use $H = 64$ to balance speed and accuracy (\cref{app:height}).

\textbf{Block width.} We set $L = 64$, the number of input channels the kernel loads at each step, so that all
row blocks of a kernel tile can share one copy of the activations (\cref{sec:kernel-prefill}). 

\textbf{Storage.} A row block stores an index per column, which fits in a byte for $L \le 256$: the total
permutation vector takes 1.4\% of the compressed 2:4 weights at $H = 64$.

\subsection{Finding the Permutations and the Mask}
\label{sec:method}

Given the block sizes $H$ and $L$, pruning a layer to \method{} requires choosing each block's permutation $\Pi_b$ and the two weights to keep in every group of four. We do this in four steps (\cref{fig:pipeline}).
\begin{enumerate}[leftmargin=*, itemsep=1pt, topsep=3pt]
\item Pass a calibration dataset (\cref{sec:eval-setup}) once through the dense model to compute the OBS
  saliency \citep{hassibi1993obs} and a modified RIA score of every weight, both defined below.
\item Apply Pool and Yu's method \citep{pool2021channel} to search for a column permutation
  within each $H \times L$ submatrix of the dense weight matrix $W$, with $i$ indexing
  rows and $j$ columns below. 
  We change only the search objective \footnote{We also end the
  search on the few submatrices where it never terminates, keeping the best permutation it visited.}.
  The original method searches for the permutation $\Pi$ that maximizes $\sum_{(i,j) \in \mathcal{K}(\Pi)} |W_{ij}|$,
  where $\mathcal{K}(\Pi)$ is the set of weights that 2:4 pruning by magnitude keeps after the columns are permuted by
  $\Pi$. For LLMs, magnitude is a poor proxy for a weight’s importance \citep{sun2024wanda,zhang2024ria}.
  We instead search for the permutation that maximizes the sum of the OBS saliency of the
  kept weights, $\sum_{(i,j) \in \mathcal{K}(\Pi)} \sobs_{ij}$, where $\mathcal{K}(\Pi)$ now keeps the two largest saliencies of
  every group of four and
  \begin{equation}
    \sobs_{ij} = \frac{W_{ij}^2}{\bigl[(XX^\top + \lambda I)^{-1}\bigr]_{jj}},
  \end{equation}
  with $X$ the layer's calibration inputs, $I$ the identity matrix, and $\lambda$ 1\% of the mean diagonal of
  $XX^\top$, as in SparseGPT \citep{frantar2023sparsegpt}.
\item Permute each block, then prune the two weights with the lowest $\rrow$ in each group of four, where:
  \begin{equation}
    \rrow(i,j) = |W_{ij}|\,\|X_j\|_2^{1/2},
  \end{equation}
  where $\|X_j\|_2$ is the norm of input channel $j$ over the calibration data. RIA \citep{zhang2024ria} scores a
  weight by $\bigl(|W_{ij}| / \sum_k |W_{ik}| + |W_{ij}| / \sum_k |W_{kj}|\bigr) \|X_j\|_2^{1/2}$. All four weights of
  a group lie in row $i$, so dividing by the row sum $\sum_k |W_{ik}|$ does not change which two are kept: $\rrow$ is
  RIA's score without its column term. In the groups that contain one of the layer's four largest-norm input
  channels, at most 0.4\% of all groups, $\sobs$ decides instead. We call this combination our pruning metric.
\item Optionally, fine-tune the pruned model by distilling the dense model \citep{hinton2015distilling}, with the
  mask fixed (\cref{sec:eval-ft}).
\end{enumerate}

Neither the format nor the kernel depends on these choices of score.

\textbf{Why the search uses OBS saliency.} The search and the pruning step make different decisions. The pruning step
compares four weights within one row; the search sums a score over all $H$ rows of a block to decide which columns
share a group. A better pruning metric is therefore not automatically a better search objective: with RIA's
score as the pruning metric on Llama-2-7B, searching RIA's score instead of magnitude gives no gain at $H = 256$ (9.32 for both),
while searching OBS saliency lowers perplexity to 9.05 at $H = 256$ and from 8.27 to 8.11 at $H = 64$ (\cref{app:rules}). 
OBS saliency
estimates how much the layer's output error grows when one weight is removed and the rest of its row compensates.
A submatrix's total saliency does not depend on the permutation, so maximizing the saliency of the remaining weights
minimizes that of the pruned ones. Their summed saliency estimates the error of pruning them together, ignoring their
interactions, which makes OBS saliency a good search objective even though \method{} leaves the remaining weights
unchanged.

\textbf{Cost.} The calibration statistics require one forward pass of the dense model, and the submatrices are
searched independently, so the search parallelizes across them. On one A30 GPU, the search takes 5.4 hours for Llama-2-7B and
3.7 hours for Llama-3.1-8B at $H = 64$.

%% file: src/kernel.tex
\section{Kernel}
\label{sec:kernel}
We first describe our fp16 prefill kernel, covering its work partition (\cref{sec:kernel-prefill}), conflict-free shared-memory bank mapping (\cref{sec:kernel-banks}), and GPU-specific tuning (\cref{sec:kernel-tuning}). Then we describe how we adapt the design for small-batch decoding (\cref{sec:kernel-decode}) and 8-bit quantization (\cref{sec:kernel-fp8}).

\subsection{Prefill: Shapes and Work Partition}
\label{sec:kernel-prefill}
\begin{figure}[t]
  \centering
  \includegraphics[width=\columnwidth,trim={0 4bp 0 0},clip]{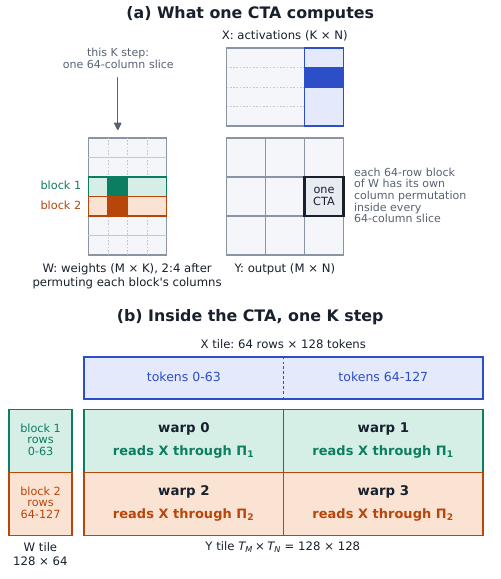}
  \caption{How the prefill kernel divides the work (RTX PRO 6000, $H=64$, $T_M = T_N = 128$). (a) The CTA tile and
  its $K$ steps. (b) One $K$ step inside the CTA: four warps read one activation tile through two permutations.}
  \label{fig:cta}
\end{figure}

In prefill, a linear layer computes $Y = WX$ over hundreds or thousands of tokens at once. \Cref{fig:cta} shows the shapes and how the work is divided. The kernel
reads from global memory:
\begin{itemize}
\item The kept weights and their 2-bit metadata (\cref{sec:bg-sptc}), stored after permuting each row block's
  columns.
\item $X$ in row-major order, so that each input channel is a contiguous row of $N$ tokens.
\item Each block's permutation lookup table $\Pi$, which stores the shared-memory row addresses for its warps.
\item The shared-memory bank offsets $F$ (\cref{sec:kernel-banks}).
\end{itemize}

Each CTA computes a $T_M \times T_N$ tile of $Y$ ($T_M$ weight rows by $T_N$ tokens). Following
cuSPARSELt's tile sizes for long prompts, we use $T_M = 256, T_N = 128$ (eight warps) on the A30 and
$T_M = T_N = 128$ (four warps) on the RTX PRO 6000. A taller tile reuses each activation slice across more weight rows,
while a smaller tile divides the output into more CTAs to occupy GPUs with more SMs (\cref{app:kernel}). The CTA steps
through $K$ one column slice ($L = 64$ channels) at a time, staging the slice's weights, $\Pi$ and $64 \times T_N$
activation tile into shared memory with asynchronous copies two steps ahead of the computation.

Within the CTA, each warp computes a $64 \times 64$ sub-tile of $Y$ using the sparse tensor-core instruction
\texttt{mma.sp.m16n8k32}. At $H = 64$, a warp's 64 weight rows lie in one row block and follow one permutation,
whereas the CTA tile spans two row blocks on the RTX PRO 6000 and four on the A30 (\cref{fig:cta}b). Because every
permutation stays inside the $L = 64$ slice, all blocks in the CTA need the same 64 rows of $X$ at each step. The CTA
therefore stages the activation slice in shared memory once, without permutation, and each warp applies its
block's permutation when loading from shared memory into registers. Warps load their kept weights and metadata as
stored, and load $32 \times 8$ activation fragments with the transposing \texttt{ldmatrix.x4} instruction, in which the
32 lanes of a warp supply 32 shared-memory row addresses (\cref{sec:bg-sptc}). Without permutation, a
kernel derives these addresses from the lane index. Our kernel instead reads them from $\Pi$ in shared memory,
reordering the channels into registers without extra reads of $X$ from global memory.

\subsection{Conflict-Free Bank Mapping}
\label{sec:kernel-banks}
\label{sec:kernel-tile}
\begin{figure*}[t]
  \centering
  \includegraphics[width=\textwidth]{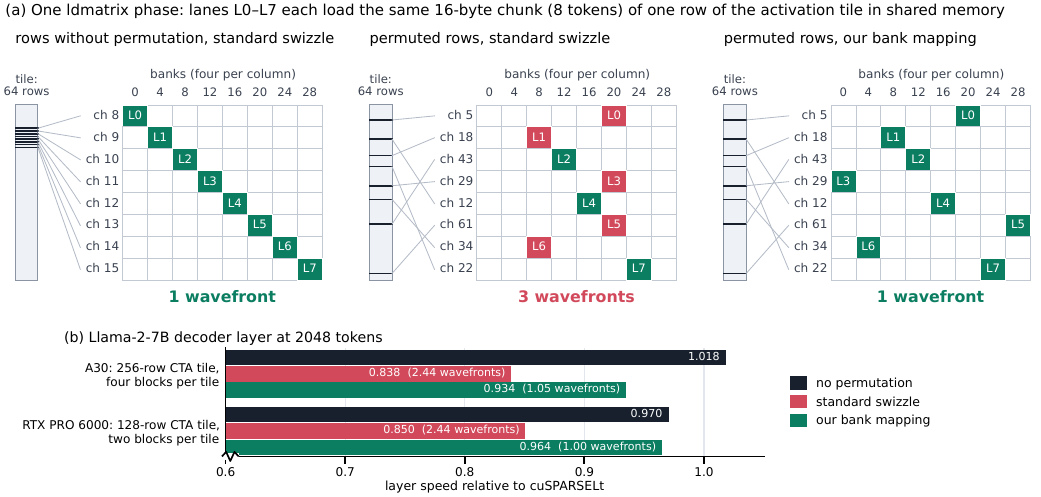}
  \caption{Serving several permutations from one activation tile ($H=64$). (a) One \texttt{ldmatrix} phase without
  permutation, and with permutation under the standard swizzle and under our bank mapping (offsets $F$). (b) Speed of
  our kernel relative to cuSPARSELt on a Llama-2-7B decoder layer at 2048 tokens, in the three cases of (a), on the
  A30 and the RTX PRO 6000.}
  \label{fig:banks}
\end{figure*}

Prior kernels that permute activations do so while copying them into shared memory, storing one copy per permutation
\citep{castro2023venom,shen2026inferfast}. 
When a CTA tile spans several row blocks, one copy per block would need
248\,KB of shared memory on the A30 and 124\,KB on the RTX PRO 6000 at $H = 64$, more than the 163 and 99\,KB a
CTA may use. Staging one activation tile without permutation and permuting during
\texttt{ldmatrix.x4} avoids this duplication, but moves the cost to shared-memory bank conflicts (\cref{fig:banks}a).
Shared memory has 32 banks, each 4 bytes wide, so one pass, called a \emph{wavefront}, serves at most 128 bytes.
The hardware therefore executes \texttt{ldmatrix.x4} in four \emph{phases}, each reading a 16-byte chunk from eight
rows of $X$. A phase whose eight rows fall in distinct banks takes one wavefront, and every bank conflict adds
another. Without permutation, these eight rows are consecutive,
and the standard XOR swizzle technique places chunk $c$ of row $r$ at bank group $c \oplus (r \bmod 8)$ (where a bank group is the four banks that hold one chunk and $\oplus$ denotes
bitwise XOR) so that all eight rows fall in distinct banks. With permutation, each phase of \texttt{ldmatrix.x4} instead accesses
scattered rows whose $(r \bmod 8)$ values often collide, resulting in bank conflicts.

We remove these conflicts by replacing $(r \bmod 8)$ with a precomputed per-row offset $F[r] \in \{0, \dots, 7\}$,
storing chunk $c$ of row $r$ at bank group $c \oplus F[r]$ when copying the activation tile into shared memory.
Each phase of \texttt{ldmatrix.x4} is conflict-free whenever its eight rows receive eight distinct offsets. We solve for $F$
offline on each 64-channel slice:
\begin{itemize}
\item \textbf{Two blocks per tile} (RTX PRO 6000 at $H = 64$, A30 at $H = 128$): A conflict-free assignment always
  exists. Across the two \texttt{ldmatrix.x4} instructions of a 64-channel slice, each block partitions the 64 rows
  into eight phases of eight rows. Viewing the eight phases of block~1 and the eight phases of block~2 as the two sides of a
  bipartite graph, each of the 64 rows is an edge joining the phase that reads it in block~1 to the phase that
  reads it in block~2. Because every phase reads eight rows, the graph is 8-regular and bipartite. By K\H{o}nig's
  edge-coloring theorem \citep{konig1916graphen}, its edges split into eight perfect matchings. Giving each matching a
  distinct offset $F[r] \in \{0, \dots, 7\}$ places one row of each offset into every phase of both blocks. This is the
  same construction used for conflict-free memory mapping in parallel turbo decoders \citep{tarable2004mapping} and
  offline GPU permutations \citep{kasagi2013offline}. Solving for $F$ taking under 90\,s on CPU for all of
  Llama-2-7B.
\item \textbf{Four blocks per tile} (A30 at $H = 64$): With $T_M = 256$, each
  row of $X$ is read in four phases, and K\H{o}nig's theorem no longer applies. We instead use simulated
  annealing on each 64-channel slice. The free variables are the 64 row offsets $F[r] \in \{0, \dots, 7\}$  and the ordering of the 16 four-column groups within each block. An \texttt{ldmatrix} phase reading rows with $d$ distinct offsets suffers $8 - d$ bank collisions. The annealer
  minimizes the total collisions $\sum (8 - d)$ across all 32 reads of the four blocks. Across Llama-2-7B, this eliminates 96\% of the bank conflicts. Each slice is annealed independently, so the work
  parallelizes across slices: it takes 68 minutes on 160 CPU cores (71 CPU-hours in total).
\end{itemize}

This shared-memory bank mapping speeds up the layer at 2048 tokens by 11\% on the A30 and 13\% on the RTX PRO 6000
(\cref{fig:banks}b). Compared with running the same kernel on 2:4 weights without permutation, supporting
per-block permutations adds under 1\% overhead on the RTX PRO 6000 and 4--9\% on the A30. For any $H \ge 64$, each warp
follows one permutation, so kernel speed barely depends on $H$. Below $H = 64$, a warp's 64 rows span multiple
blocks: at $H = 32$, each warp loads activation fragments twice per step, doubling the shared-memory reads of $X$, and
eight blocks per tile reintroduce bank conflicts, making the A30 kernel 16\% slower than at $H = 64$
(\cref{app:kernel}).

\subsection{Matching cuSPARSELt}
\label{sec:kernel-tuning}
With the permutations nearly free, the remaining gap to cuSPARSELt comes from ordinary GEMM tuning. The two GPUs
need different tuning because different resources limit them: the L2 cache and partial last waves on the A30,
instruction issue on the RTX PRO 6000. Each gain below compares the kernel with and without that optimization on the
Llama-2-7B layer; \cref{app:kernel} gives the per-shape results.

\textbf{Grouped tile order (A30).} The GPU starts CTAs in index order, so the mapping from CTA index to output
tile decides which weight and activation tiles are in use at the same time. If the tiles are taken one 128-token
column at a time, a wave on the gate or up projection reads nearly all of that projection's weights, about
twice the L2 cache, and the weights are evicted before the next column reuses them. Ordering
the tiles in groups of eight tile rows, as CUTLASS does~\citep{cutlass}, keeps a wave's weights and activations
in L2 while the wave reuses them, and speeds up the layer by 5--9\% from 512 to 8192 tokens.

\textbf{Balancing the last wave (A30).} At 512 tokens an attention projection has 64 output tiles for the A30's
56 SMs, so its second wave leaves 48 SMs idle. The kernel spreads the last wave's work over all SMs and adds the
partial sums through a small buffer in global memory, using Stream-K~\citep{osama2023streamk} for $K = 4096$ and
split-K for the down projection ($K = 11008$). This makes the layer 33\% faster at 512 tokens and 1--2\% slower from 2048
tokens, where the last wave is a small part of the work.

\textbf{Fewer instructions between MMAs (RTX PRO 6000).} With cuSPARSELt's $128 \times 128$ tile, one CTA of four
warps runs per SM, so each warp scheduler has a single warp, and nothing else can issue while that warp computes
addresses and issues copies. Removing address arithmetic from the main loop first made the layer 9--10\% faster. The
copies, issued together at each step, still left the tensor cores idle, so we split them into four chunks placed
between groups of MMAs. The compiler moves MMAs freely around inline assembly but keeps shared-memory accesses in
program order, so we pin each chunk by placing it just before the \texttt{ldmatrix} whose fragment a later group of
MMAs needs. This makes the layer 4--7\% faster; without pinning, the same chunks gain
0--2\%.

\subsection{Decode}
\label{sec:kernel-decode}
The prefill kernel reuses each weight across many tokens. A decode step instead multiplies every weight matrix by
one token per sequence, so at batches of up to 32 sequences it is limited by reading the weights from DRAM. At $N \le 32$,
the prefill kernel's $T_N=128$ tile is mostly padding and the output has a single column of tiles, resulting in too few CTAs to
occupy the GPU. When used for decode, the prefill kernel runs at only 0.71--0.88 of dense speed and 0.48--0.68 of cuSPARSELt's. We therefore add a separate decode kernel.

\textbf{Narrow token tile and split-K.} The dense operand of \texttt{mma.sp.m16n8k32} is eight tokens wide, so
the decode kernel pads the batch only to the next multiple of eight. To keep enough weight bytes in flight, each CTA
covers one to four 64-row blocks and only part of the $K$ dimension (split-K), and streams its weights through a
deep \texttt{cp.async} pipeline. As in prefill, the row blocks of a CTA
share one staged activation slice, and each warp applies its block's permutation through its \texttt{ldmatrix} row
addresses.

\textbf{Gather cost.} The decode kernel does not use the bank mapping discussed in \cref{sec:kernel-banks}. So, its permuted \texttt{ldmatrix} reads cause bank conflicts. These conflicts are not a bottleneck. According to our profiling, the decode kernel is memory bound. Streaming the weights takes 80\% (RTX PRO 6000) and 84\% (A30) of the GPU's peak DRAM bandwidth (\cref{app:kernel-decode}). This memory traffic hides the shared-memory bank conflicts. 

\subsection{W8A8 Quantization}
\label{sec:kernel-fp8}
\begin{figure}[t]
  \centering
  \includegraphics[width=\columnwidth]{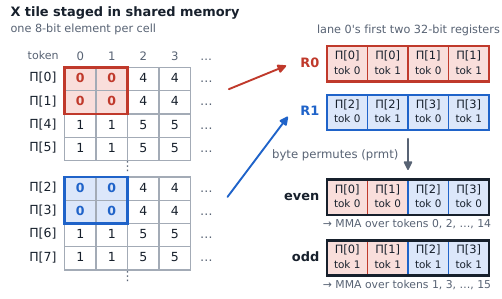}\par
  \caption{How the 8-bit kernel loads permuted activations for the MMA. Left: part of the activation tile that one \texttt{ldmatrix.x4.trans.b16} reads. $\Pi[k]$ is the channel index specified by the permutation. Each cell is an 8-bit value, numbered by the lane that receives it. Right: R0 and R1 are the first two of the four 32-bit registers that lane 0 receives from the \texttt{ldmatrix} instruction. A byte permutation is necessary to ensure each register contains 4 channels of the same token, required by the following \texttt{mma.sp} instruction.}
  \label{fig:prmt}
\end{figure}

To support 8-bit weights and activations (W8A8) with per-channel weight scales and per-token activation scales, we extend both the prefill and decode kernels to FP8 (E4M3) and INT8 on the RTX PRO 6000 and INT8 on the A30.
Adapting the kernels requires three main changes. First, we switch to the 8-bit sparse tensor-core instruction \texttt{mma.sp.m16n8k64}. Second, we apply the per-channel and per-token scales in the kernel epilogue. Third, we reuse the 16-bit transposing \texttt{ldmatrix} instruction (the A30 has no 8-bit
transposing \texttt{ldmatrix}, and the RTX PRO 6000's was 2--4\% slower) to load pairs of 8-bit values and apply one byte permutation (\texttt{prmt}) per register so that each register holds four channels of the same token (\cref{fig:prmt}).

%% file: src/results.tex
\section{Evaluation}
\label{sec:eval}
We test whether per-block permutations improve accuracy before and after fine-tuning, and what they cost at inference.

\subsection{Setup}
\label{sec:eval-setup}
\textbf{Models and evaluation.} We prune Llama-2-7B~\citep{touvron2023llama2} and
Llama-3.1-8B~\citep{grattafiori2024llama3} to 2:4 in all seven attention and MLP projections of every layer (q, k, v,
o, gate, up and down); embeddings and the output head stay dense, as in all baselines. We use the C4 training set (128 sequences of 2048 tokens) as the calibration dataset, as in SparseGPT and RIA. We report
perplexity on WikiText-2~\citep{merity2017wikitext} at sequence length 2048, and zero-shot accuracy on
HellaSwag, ARC-Easy, ARC-Challenge and OpenBookQA.

\textbf{Baselines.} \Cref{tab:main} compares six types of baselines. 1.~The dense model. 2.~50\%
unstructured pruning: RIA. This shows the accuracy the 2:4 structure costs. 3.~Training-free 2:4 methods without
permutation: Wanda, SparseGPT and ALPS. SparseGPT and ALPS apply an additional update to the kept weights. 4.~2:4
pruning methods with one column permutation per matrix: RIA 2:4 and PermLLM. PermLLM requires training to learn the
permutation. 5.~2:4 sparsity mask entirely learned through training: MaskLLM. 6.~Our own pruning metric without
permutation separates the gain of per-block permutations from that of the metric. We rerun every method from its
released code with our calibration data (\cref{app:baselines}), except for MaskLLM where we directly use its pre-trained masks.

\textbf{Hardware and timing.} We time on an NVIDIA A30 (Ampere, 56 SMs) and an RTX PRO 6000 Blackwell Server
Edition (188 SMs). Dense layers run through PyTorch (cuBLAS). The 2:4 baseline is cuSPARSELt with its fastest plan
for each shape (version 0.10.0 on the RTX PRO 6000, where it is faster, and 0.8.1 on the A30). We call it both through
its C API, which can run split-K plans, and through PyTorch, and report the faster of the two. We capture each measured
forward pass or layer in a CUDA graph and report the median time over repeated replays. 

\subsection{Training-Free Perplexity}
\label{sec:eval-main}
\Cref{tab:main} compares our \method{} with the baseline methods without any fine-tuning of the remaining parameters. \Method{} at $H = 64$ reaches a perplexity of 7.90 on Llama-2-7B and 12.92 on Llama-3.1-8B. For both models, this perplexity is lower
than that of every training-free 2:4 method that we tested, including SparseGPT and ALPS, which update the kept weights using calibration data. Among the methods that require training, our method beats PermLLM, which learns the permutation. MaskLLM's learned mask provides a lower perplexity than our method. However, MaskLLM is significantly more expensive, requiring
about 1,280 A100-hours to learn the mask. In comparison, \method{} requires 5.4 A30-hours to find its permutations. Zero-shot accuracy ranks the masks
similarly: \method{} leads the two per-matrix methods we scored by about four points on both models and ties MaskLLM
on Llama-2-7B, but trails MaskLLM by 5.2 points on Llama-3.1-8B.

Comparing \method{} with and without block-wise permutations isolates the effect of the format from that of our pruning metric (\cref{app:rules}). Without permutations, our pruning metric reaches 9.89 on Llama-2-7B and 22.93 on Llama-3.1-8B, similar to ALPS and Wanda, whereas adding $H = 64$ block permutations under the same metric lowers perplexity to 7.90 and 12.92.

\begin{table*}[t]
  \centering
  \caption{WikiText-2 perplexity (PPL) at 50\% sparsity and mean zero-shot accuracy (\%) across four tasks (Appendix \cref{tab:zeroshot}), before and after 200M tokens of distillation fine-tuning. Bold: best 2:4 result in each column. Italics: best \emph{training-free} 2:4 result. $^\ddagger$Uses PermLLM's best reported slice widths (128 columns on Llama-2-7B and 64 on Llama-3.1-8B).}
  \label{tab:main}
  \small
  \setlength{\tabcolsep}{4pt}
  \begin{tabular}{llrrrrrrrr}
  \toprule
  & & \multicolumn{4}{c}{Llama-2-7B} & \multicolumn{4}{c}{Llama-3.1-8B} \\
  \cmidrule(lr){3-6}\cmidrule(lr){7-10}
  & & \multicolumn{2}{c}{No fine-tuning} & \multicolumn{2}{c}{Fine-tuned} & \multicolumn{2}{c}{No fine-tuning}
  & \multicolumn{2}{c}{Fine-tuned} \\
  \cmidrule(lr){3-4}\cmidrule(lr){5-6}\cmidrule(lr){7-8}\cmidrule(lr){9-10}
  Method & Permutation & PPL & Zero-shot & PPL & Zero-shot & PPL & Zero-shot & PPL & Zero-shot \\
  \midrule
  Dense & -- & 5.47 & 52.07 & -- & -- & 6.24 & 56.51 & -- & -- \\
  RIA, 50\% unstructured & -- & 6.81 & 47.53 & 6.20 & 49.90 & 9.44 & 48.17 & 7.64 & 53.79 \\
  \midrule
  Wanda 2:4 & -- & 12.11 & 39.33 & -- & -- & 22.57 & 35.74 & -- & -- \\
  SparseGPT 2:4 & -- & 10.95 & 40.83 & -- & -- & 16.01 & 40.40 & -- & -- \\
  ALPS 2:4 & -- & 9.85 & 42.69 & -- & -- & 14.29 & 41.92 & -- & -- \\
  RIA 2:4 & per matrix & 10.00 & 41.32 & -- & -- & 19.12 & 38.98 & -- & -- \\
  \midrule
  PermLLM$^{\ddagger}$ & per matrix & 9.08 & 41.67 & 6.93 & 47.34 & 13.59 & 40.24 & 8.91 & 50.59 \\
  MaskLLM & -- & \textbf{7.34} & 45.77 & 7.03 & 47.11 & \textbf{9.17} & \textbf{48.99} & 8.80 & 49.60 \\
  \midrule
  Our pruning metric & -- & 9.89 & 41.83 & -- & -- & 22.93 & 36.46 & -- & -- \\
  \Method{}, $H = 128$ & per 128 rows & 8.31 & 44.64 & -- & -- & 14.25 & 42.50 & -- & -- \\
  \Method{}, $H = 64$ & per 64 rows & 7.90 & 45.72 & \textbf{6.56} & \textbf{48.15} & 12.92 & 43.79
  & \textbf{8.29} & \textbf{51.53} \\
  \Method{}, $H = 32$ & per 32 rows & \textit{7.61} & \textbf{46.64} & -- & -- & \textit{11.66} & \textit{44.57} & -- & -- \\
  \bottomrule
  \end{tabular}
\end{table*}

\subsection{Recovery Fine-Tuning}
\label{sec:eval-ft}
Fine-tuning a sparse model by distilling the dense model is a cheap and effective way to recover some of the loss incurred by pruning. In this section we examine whether fine-tuning erases the advantage of \method{} over the baselines that we saw in \cref{sec:eval-main}. We choose the strongest baselines (RIA 50\% unstructured, PermLLM and MaskLLM) for this experiment. Specifically, the pruned models are trained to match the dense model's next-token distributions on C4 text outside the calibration data. We fine-tune every pruned model on 200M tokens because of compute constraints. A limited learning rate sweep (two or three rates between $3 \times 10^{-6}$ and $10^{-4}$, 10M tokens each) is done for each method to control the learning rate's influence on the result.

Fine-tuning narrows the gap between per-matrix and per-block permutations without closing it (\cref{fig:teaser},
left). \Method{}'s lead over PermLLM in perplexity shrinks from 1.18 without fine-tuning to 0.37 after 200M tokens on Llama-2-7B (\cref{app:ft}), and from 0.67 to 0.62 after 200M tokens on Llama-3.1-8B.
Measured in fine-tuning tokens, the lead
is large: after 200M tokens, PermLLM is still behind \method{}'s 5M-token result on Llama-2-7B and its
20M-token result on Llama-3.1-8B.
MaskLLM, which requires extensive training to learn the sparsity mask, starts with lower perplexity than \method{} (and higher zero-shot accuracy on Llama-3.1-8B) but improves the least with fine-tuning. MaskLLM's lead is reversed within 2.5M tokens on Llama-2-7B and within 10M tokens on Llama-3.1-8B.

We observe that fine-tuning is more important for Llama-3.1-8B, as it closes more of the gap between \method{} and the dense model. This is likely in part because Llama-3.1-8B was trained on many more tokens per parameter than Llama-2-7B (about 1,900 against 300: 15T tokens~\citep{grattafiori2024llama3} against 2T~\citep{touvron2023llama2}), and thus suffers more damage when 50\% of its projection weights are pruned.

\subsection{End-to-End Speed}
\label{sec:eval-e2e}
Having shown that per-block permutations improve model accuracy, we now measure what they cost in inference speed. \Cref{tab:speed} reports the speed of the whole Llama-2-7B forward pass with the linear layers executed by cuBLAS, cuSPARSELt and our kernels.

\textbf{Prefill.} From 2048 tokens, \method{} runs at 95--98\% of cuSPARSELt's speed on both GPUs and
1.30--1.39$\times$ faster than dense, against 1.34--1.41$\times$ for cuSPARSELt. From 512 to 4096 tokens, attention
takes only 3--10\% of the dense model's prefill time and the linear layers 82--92\%. Timed alone in the same runs,
our linear layers run at 96--99\% of cuSPARSELt's speed from 2048 tokens, close to the end-to-end ratios, and
1.37--1.52$\times$ faster than dense. Short prompts are the weak spot. At 128
tokens every projection has fewer output tiles than the number of SMs on a GPU, and cuSPARSELt switches to a narrower tile that
our prefill kernel lacks, so \method{} runs at 0.87$\times$ dense speed on the RTX PRO 6000 and 1.00$\times$ on the A30.

\textbf{Decode.} Our decode step runs 1.50--1.59$\times$ faster than dense at batch 1 and 1.27--1.34$\times$ faster at batch 32. Against cuSPARSELt, our decode step is 1.08$\times$ faster at batch 1 and
about the same at batch 16--32 (1.01--1.02$\times$) on the RTX PRO 6000. Part of the difference comes from attention whose cost is not affected by spmm kernel choice. Its share of our decode step grows from 7--11\% at batch 1 to 29--32\% at batch 16 and
43--44\% at batch 32. On the A30, our step is 1.02$\times$ faster at batch 1 but 2--6\% slower at batch 16--32,
because our linear layers slow down as the batch grows while cuSPARSELt's stay nearly constant. This comes from a
trade-off in the height of $Y$ tile each CTA computes. A shorter tile of $Y$ means
launching more CTAs each copying the same activation $X$. A taller $Y$ reduce access to $X$ but leaves fewer CTAs. With small batch sizes (1 to 8), the fastest configuration have each CTA compute 64 rows of $Y$, launching 128--1376 CTAs per
layer. With larger batch size $X$ becomes larger and repeated access becomes expensive so setting the $Y$ tile height to 256 is faster. However they leave the kernel with only 48 CTAs out of 56 available SMs on a A30, too few to keep its memory busy.

\begin{table}[t]
  \centering
  \caption{Llama-2-7B inference speed of \method{} ($H = 64$) relative to cuSPARSELt in the same precision. Each decode step is averaged over 128 generated tokens.}
  \label{tab:speed}
  \small
  \setlength{\tabcolsep}{5pt}
  \begin{tabular*}{\columnwidth}{@{\extracolsep{\fill}}lrrrr}
  \toprule
  & \multicolumn{2}{c}{RTX PRO 6000} & \multicolumn{2}{c}{A30} \\
  \cmidrule(lr){2-3}\cmidrule(lr){4-5}
  Setting & fp16 & FP8 & fp16 & INT8 \\
  \midrule
  \multicolumn{5}{l}{\rlap{\emph{Prefill, prompt length}}} \\
  512  & 0.85 & 1.05 & 1.03 & 0.95 \\
  2048 & 0.96 & 1.07 & 0.95 & 0.85 \\
  4096 & 0.97 & 1.08 & 0.98 & 0.86 \\
  \midrule
  \multicolumn{5}{l}{\rlap{\emph{Decode, batch size}}} \\
  1  & 1.08 & 1.23 & 1.02 & 1.06 \\
  16 & 1.02 & 1.16 & 0.98 & 1.03 \\
  32 & 1.01 & 1.11 & 0.94 & 0.97 \\
  \midrule
  \multicolumn{5}{l}{\rlap{\emph{Generation: 2048-token prompt, 256 generated tokens}}} \\
  latency & 1.04 & 1.14 & 1.00 & 1.04 \\
  \bottomrule
  \end{tabular*}
\end{table}

\subsection{8-bit quantization}
\label{sec:eval-fp8}
In this section we examine the effect of quantization in terms of perplexity and speed on the pruned models produced by our method and the most competitive baselines (with and without fine-tuning). The quantization scheme and kernel adjustments are described in \cref{sec:kernel-fp8}.
The effect on perplexity is shown in \cref{tab:fp8}.
Generally, we observe that quantization raises the perplexity slightly, with INT8 quantization costing slightly more than FP8. The effect of quantization is relatively uniform across all methods, so it does not significantly change the gaps between methods observed in fp16. 
On models with fine-tuning, the gaps between
methods change by at most 0.03, so \method{} keeps its lead over PermLLM and over MaskLLM. 
Models without fine-tuning are slightly more sensitive to quantization. On Llama-3.1-8B \method{}'s lead over PermLLM narrows from 0.67 to 0.59 in FP8 and 0.53 in INT8, while on
Llama-2-7B it stays at 1.15--1.19.

The 8-bit columns of \cref{tab:speed} show the end-to-end speed with our 8-bit prefill and decode kernels, in
FP8 on the RTX PRO 6000 and in INT8 on the A30. In general our kernels perform similarly to cuSPARSELt.
On the A30, our prefill kernel runs at 85--86\% of cuSPARSELt's speed at 2048 and 4096 tokens. The A30 has fewer
but wider SMs than the RTX PRO 6000. Per clock, each does twice the 8-bit tensor-core work, which leaves half as many
issue slots per MMA for the byte permute (\cref{fig:prmt}). In FP8, our prefill and decode run
1.05--1.08$\times$ and 1.11--1.23$\times$ faster than cuSPARSELt's respectively. Most of this lead comes from
cuSPARSELt's FP8 kernels, which are slower than its own INT8 kernels on the same GPU, whereas ours run at the same
speed in both formats (\cref{tab:app-decode,tab:app-8bit}).
In a whole request, a 2048-token prompt followed by 256 generated tokens, prefill takes under 5\% of the time, so
the decode steps decide the speed. On the A30, our prefill takes 22~ms longer than cuSPARSELt's, but the 256 decode
steps take 151~ms less, and the request as a whole is 1.04$\times$ faster.

\begin{table}[t]
  \centering
  \caption{W8A8 WikiText-2 perplexity with and without fine-tuning. Bold: lowest 2:4 perplexity
  in each column.}
  \label{tab:fp8}
  \footnotesize
  \setlength{\tabcolsep}{2.6pt}
  \begin{tabular}{lrrrrrr}
  \toprule
  & \multicolumn{3}{c}{Llama-2-7B} & \multicolumn{3}{c}{Llama-3.1-8B} \\
  \cmidrule(lr){2-4}\cmidrule(lr){5-7}
  & fp16 & FP8 & INT8 & fp16 & FP8 & INT8 \\
  \midrule
  \multicolumn{7}{l}{\emph{No fine-tuning}} \\
  Dense & 5.47 & 5.49 & 5.58 & 6.24 & 6.29 & 6.36 \\
  RIA, 50\% unstr. & 6.81 & 6.85 & 7.02 & 9.44 & 9.57 & 9.74 \\
  PermLLM & 9.08 & 9.17 & 9.33 & 13.59 & 13.77 & 13.90 \\
  MaskLLM & \textbf{7.34} & \textbf{7.37} & \textbf{7.52} & \textbf{9.17} & \textbf{9.22} & \textbf{9.29} \\
  Ours, $H = 64$ & 7.90 & 7.98 & 8.18 & 12.92 & 13.18 & 13.37 \\
  \midrule
  \multicolumn{7}{l}{\emph{Fine-tuned}} \\
  RIA, 50\% unstr. & 6.20 & 6.23 & 6.31 & 7.64 & 7.68 & 7.76 \\
  PermLLM & 6.93 & 6.96 & 7.06 & 8.91 & 8.97 & 9.04 \\
  MaskLLM & 7.03 & 7.06 & 7.20 & 8.80 & 8.84 & 8.92 \\
  Ours, $H = 64$ & \textbf{6.56} & \textbf{6.59} & \textbf{6.70} & \textbf{8.29} & \textbf{8.34} & \textbf{8.41} \\
  \bottomrule
  \end{tabular}
\end{table}

%% file: src/appendix.tex
\section{Block Height and Search Details}
\label{app:height}
\label{app:search}
\label{app:diagnostic}
\Cref{tab:height-cost} reports the perplexity, search time (hours on one A30 GPU for Llama-2-7B), permutation storage (and its share of the 6948\,MiB compressed weights and metadata on Llama-2-7B), and decoder-layer speed at 2048 tokens across block heights $H$. At $H = 1$ the permutations would take nearly as much
memory as the compressed weights themselves.

\begin{table}[H]
\centering
\caption{Accuracy and system costs across block heights $H$. Perplexity under our metric without weight update on
Llama-2-7B (L2) and Llama-3.1-8B (L3.1). Speed of one Llama-2-7B decoder layer relative to cuSPARSELt, with our first
metadata layout (A30 on one node). --: no kernel built. $^\dagger$cuSPARSELt
itself.}
\label{tab:height-cost}
\small
\setlength{\tabcolsep}{2.5pt}
\begin{tabular}{lrrrrrr}
\toprule
& \multicolumn{2}{c}{Perplexity} & Search & Storage & \multicolumn{2}{c}{Speed} \\
\cmidrule(lr){2-3}\cmidrule(lr){6-7}
$H$ & L2 & L3.1 & (h) & (MiB) & RTX & A30 \\
\midrule
1 & 7.06 & 9.80 & -- & 6176 (89\%) & -- & -- \\
32 & 7.61 & 11.66 & 8.8 & 193 (2.8\%) & -- & 0.80 \\
64 & 7.90 & 12.92 & 5.4 & 96.5 (1.4\%) & 0.96 & 0.95 \\
128 & 8.31 & 14.25 & 4.0 & 48.3 (0.7\%) & 0.96 & 0.95 \\
256 & 8.52 & 15.88 & 2.2 & 24.1 (0.3\%) & -- & 0.97 \\
Per matrix & 9.54 & 19.71 & 2.8 & 1.1 (0.02\%) & 1$^\dagger$ & 1$^\dagger$ \\
\bottomrule
\end{tabular}
\end{table}

\paragraph{Per-row permutations ($H = 1$) and slice width $L$.} With one permutation per row, 2:4 sparsity can keep any half of the weights in each row, or in each slice of $L = 64$ columns, because any 32 kept weights out of 64 can be arranged into 16 groups of four with two kept weights each. No search is needed at $H = 1$; the $H = 1$ row in \cref{tab:height-cost} simply keeps the 32 highest-scoring weights of each row in each slice. Confining permutations to slices of $L = 64$ columns (\cref{sec:format-def}) costs little accuracy: ranking Llama-2-7B weights by RIA's score from dense-model statistics without weight updates gives 6.80 for 50\% unstructured pruning, 11.14 for 2:4 without permutation, 6.78 for $H = 1$ across the whole row, and 6.98 for $H = 1$ with $L = 64$.

\paragraph{The search and parallelization.} NVIDIA Apex's implementation of Pool and Yu's search~\citep{pool2021channel} starts from the identity permutation and repeatedly takes two groups of four columns, tries
every way to split their eight columns into two new groups, and applies the split that most increases the kept sum
(over all rows, the two largest entries of every group); when no split improves, it makes random escape moves.
We run eight worker processes per GPU under CUDA's multi-process service, with a separate random seed per submatrix so that the result does not depend on worker assignment.

\paragraph{Ending searches that cycle.} Apex accepts a move when its float32 gain exceeds $3.05 \times 10^{-4}$, so on submatrices whose kept sum reaches about $10^3$, float32 rounding errors can exceed that threshold and cause the search to cycle forever. We track the objective in float64 and stop after 100 rounds without progress (or 5000 rounds total), returning the best permutation visited; converging submatrices (including all submatrices at $H = 64$ on both models) are bit-identical to an unchecked search. The float64 bookkeeping makes the search about 1.6$\times$ slower (5.4
instead of 3.4 A30-hours at $H = 64$), and every search time in \cref{tab:height-cost} includes it except the one at
$H = 256$.

\section{Search Objectives and Pruning Metrics}
\label{app:rules}
This appendix gives the measurements behind the two scores of \cref{sec:method}. Unless noted, every number is WikiText-2 test perplexity at sequence length 2048,
without any weight update.

\paragraph{Pruning metric.} \Cref{tab:rules} compares 2:4 pruning metrics on
Llama-2-7B (all computed from dense-model statistics, with $H = 256$ and 64 using our OBS-saliency search and the per-matrix column using a magnitude search on RIA's 50\% unstructured model; our OBS-saliency search gives 9.54 under our metric). Dropping RIA's column term ($\rrow$) helps at every block height, whereas Wanda's score is worse at every height and magnitude alone collapses. $\sobs$ beats $\rrow$ without permutation, with one permutation per matrix and at $H = 256$, but not at
$H = 64$. Our metric ($\rrow$, switching to $\sobs$ in groups touching a layer's four largest-norm input channels) is the best at every block height we tested, while the mirror metric ($\sobs$ everywhere, switching to $\rrow$ in those groups) is best without permutation and with one permutation per matrix. We use our metric for every mask so that comparisons isolate the permutations; it is also better than the mirror metric on PermLLM's permutation (8.89 against 9.18). Per-block permutations help under every metric: each activation-aware metric gains 1.5 to 3.4 at
$H = 64$ over its own mask without permutation. \Cref{tab:llama3-rules} repeats the comparison on Llama-3.1-8B, where
the metrics rank at $H = 64$ as they do on Llama-2-7B.

\paragraph{Why our metric switches to $\sobs$ on four channels.}
\label{app:massive}
In Llama-2-7B, two hidden dimensions take values thousands of times larger than the rest on the first token and on
delimiter tokens, from the second layer on~\citep{sun2024massive}. Every linear layer that reads the residual stream
(the q, k, v, gate and up projections) sees them, and they dominate those layers' input norms. Since $\rrow$ scales
each weight by its input channel's norm, it keeps a larger share of the weight in those channels' columns than $\sobs$
does (0.63 against 0.50 at $H = 64$). Deciding the groups that contain one of a layer's four largest-norm input
channels, about 0.4\% of all groups, by $\sobs$ lowers perplexity at $H = 64$ from 8.00 to 7.90 (\cref{tab:rules}).
Every other variant we tried that keeps more weight on these channels, such as swapping kept and pruned weights to
lower each layer's output error~\citep{zimmer2025sparseswaps} or choosing the mask jointly with the weight
update~\citep{meng2024alps}, lowers the layer-wise output error but raises perplexity.

\begin{table}[H]
\centering
\caption{WikiText-2 perplexity across pruning metrics and block heights on Llama-2-7B.}
\label{tab:rules}
\small
\setlength{\tabcolsep}{4pt}
\begin{tabular}{lrrrr}
\toprule
Metric & None & Per matrix & $H = 256$ & $H = 64$ \\
\midrule
Magnitude $|W_{ij}|$ & 37.77 & 49.05 & 18.48 & 12.44 \\
Wanda & 11.84 & 11.22 & 9.59 & 8.43 \\
RIA's score & 11.14 & 10.68 & 9.05 & 8.11 \\
$\rrow$ & 10.73 & 10.09 & 8.85 & 8.00 \\
$\sobs$ & 9.66 & 9.70 & 8.76 & 8.19 \\
Mirror & \textbf{9.55} & \textbf{9.49} & 8.57 & 8.03 \\
Our metric & 9.89 & 9.53 & \textbf{8.52} & \textbf{7.90} \\
\bottomrule
\end{tabular}
\end{table}

\begin{table}[H]
\centering
\caption{WikiText-2 perplexity across pruning metrics on Llama-3.1-8B ($^\ast$uses $\rrow$ on the top 0.1\% largest-norm input channels).}
\label{tab:llama3-rules}
\small
\setlength{\tabcolsep}{4pt}
\begin{tabular}{lrr}
\toprule
Metric & None & $H = 64$ \\
\midrule
Wanda & 22.64 & 13.58 \\
$\rrow$ & 23.18 & 12.97 \\
$\sobs$ & 21.41 & 13.55 \\
Mirror$^\ast$ & \textbf{21.11} & 13.29 \\
Our metric & 22.93 & \textbf{12.92} \\
\bottomrule
\end{tabular}
\end{table}

\paragraph{Search objective.} Beyond the $H = 64$ comparison in \cref{sec:method}, searching OBS saliency instead of magnitude on Llama-2-7B (with RIA's score as the pruning metric) also lowers perplexity at $H = 256$ across two search seeds, from 9.32 to 9.05 and from 9.36 to 9.11.

\section{Kernel Details}
\label{app:kernel}

This appendix gives the prefill kernel's speed per weight shape and the effect of each optimization, and then
details the copy pipeline, the last-wave schedules and the other kernel variants. The prefill measurements use the
seven linear layers of a Llama-2-7B decoder layer at $H = 64$, namely the q, k, v and o projections ($4096 \times 4096$,
output rows $\times$ input channels), the gate and up projections ($11008 \times 4096$) and the down projection
($4096 \times 11008$), at $N = 128$ to 8192 tokens. The weights are random 2:4 values with the searched permutations
of the model's first decoder layer, so the \method{} kernel reads shared memory as it does in the model, and cuSPARSELt
multiplies the same kept values without permutation. Speed is cuSPARSELt's time divided by \method{}'s, timed as in
\cref{sec:eval-setup} except that cuSPARSELt 0.8.1 is called through PyTorch's binding on both GPUs, which cannot run
its split-K plans. A layer's speed weights each shape by how often it occurs (four attention projections, two gate/up,
one down).

\subsection{Speed per Shape}
\label{app:kernel-shapes}

\begin{table}[H]
\centering
\caption{Prefill speed of \method{} ($H = 64$) relative to cuSPARSELt across the linear layers of a Llama-2-7B decoder layer.}
\label{tab:app-shapes}
\small
\setlength{\tabcolsep}{3pt}
\begin{tabular}{rrrrrrrrr}
\toprule
& \multicolumn{4}{c}{RTX PRO 6000} & \multicolumn{4}{c}{A30} \\
\cmidrule(lr){2-5}\cmidrule(lr){6-9}
$N$ & attn & gate/up & down & layer & attn & gate/up & down & layer \\
\midrule
128  & 0.50 & 0.77 & 0.46 & 0.55 & 0.57 & 0.79 & 0.54 & 0.62 \\
512  & 0.87 & 0.97 & 0.87 & 0.91 & 1.18 & 0.99 & 1.00 & 1.05 \\
2048 & 0.97 & 0.98 & 0.95 & 0.97 & 0.92 & 1.00 & 0.90 & 0.95 \\
8192 & 0.98 & 0.95 & 0.97 & 0.97 & 0.95 & 1.13 & 1.00 & 1.04 \\
\bottomrule
\end{tabular}
\end{table}

The speed for each shape in \cref{tab:app-shapes} depends mainly on how many waves it fills.

\paragraph{128 tokens.} Every projection has fewer CTA tiles than the GPU has SMs (0.17 to 0.46 waves on the RTX PRO
6000, 0.29 to 0.77 on the A30), and the kernel runs one CTA per tile, so most SMs idle. cuSPARSELt runs the layer
1.6--1.8 times as fast. Splitting $K$ across CTAs could fill the GPU, but neither of our last-wave schedules
(\cref{app:kernel-splitk}) applies below one wave; we have not tuned this regime.

\paragraph{512 tokens.} On the RTX PRO 6000 the attention and down projections have 128 tiles, 0.68 of a wave, so
each SM computes at most one tile. cuSPARSELt uses the same tile (as identified by its kernel name in Nsight Compute) and leaves the
same SMs idle, yet the \method{} kernel runs at only 0.87 of its speed on these shapes, against 0.95--0.98 from 2048 tokens;
we have not found the cause. On the A30 the same projections have 64 tiles, 1.14 waves, and the last-wave schedules
spread the second wave over all SMs: the attention projections run 1.18$\times$ as fast as cuSPARSELt. Because
cuSPARSELt could not split $K$ here, the ratios at 512 tokens and below may overstate \method{}'s speed against a cuSPARSELt
free to do so. Against the faster of PyTorch's binding and cuSPARSELt's own interface, which can split $K$
(\cref{sec:eval-setup}), the whole model's prefill runs at 0.56 and 0.85 of cuSPARSELt's speed at 128 and 512
tokens on the RTX PRO 6000, and at 0.67 and 1.03 on the A30.

\paragraph{2048 and 8192 tokens.} Every projection fills at least 2.7 waves. On the RTX PRO 6000 every shape runs at
0.95--0.98 of cuSPARSELt. On the A30 the ratio ranges from 0.90 (down projection, 2048 tokens) to 1.13 (gate and up
projections, 8192 tokens), the shape where the grouped tile order gains most (\cref{app:kernel-ablation}).

\paragraph{Variation across GPUs of one type.} On three RTX PRO 6000 nodes the layer ratio agrees within 1\%. On the
A30 it depends on the node: with the same code, the layer runs at 0.89 to 0.95 of cuSPARSELt at 2048 tokens on four
nodes. Between two of them, cuSPARSELt's time changed by 5\% and \method{}'s by 2--4\% in the opposite direction; we have not
identified why. The A30 columns of \cref{tab:app-shapes} come from one node.

\subsection{Effect of Each Optimization}
\label{app:kernel-ablation}

\begin{table*}[t]
\centering
\caption{Prefill speedup (\%) from each kernel optimization on a Llama-2-7B decoder layer ($H = 64$), comparing the kernel with the optimization against the baseline in parentheses (g/u is gate and up; $^\dagger$measured before adding the copy interleave; $^\ddagger$measured with unpermuted rows; $^\S$not in the final kernel). Measured with an earlier metadata layout that made the layer 1--3\% slower.}
\label{tab:app-ablation}
\footnotesize
\setlength{\tabcolsep}{2.6pt}
\begin{tabular}{llrrrrrrrrrrrr}
\toprule
& & \multicolumn{4}{c}{$N = 512$} & \multicolumn{4}{c}{$N = 2048$} & \multicolumn{4}{c}{$N = 8192$} \\
\cmidrule(lr){3-6}\cmidrule(lr){7-10}\cmidrule(lr){11-14}
GPU & Optimization (instead of) & attn & g/u & down & layer & attn & g/u & down & layer & attn & g/u & down & layer \\
\midrule
A30 & Bank mapping (standard swizzle) & 19 & 22 & 12 & 19 & 17 & 12 & 10 & 13 & 15 & 16 & 11 & 15 \\
    & One activation copy (two copies) & 25 & 28 & 24 & 26 & 22 & 15 & 19 & 18 & 20 & 20 & 23 & 21 \\
    & Grouped tile order (by token column) & 1 & 9 & 1 & 5 & 6 & 10 & $-3$ & 6 & $-1$ & 18 & 3 & 9 \\
    & Last-wave schedules (one CTA per tile) & 52 & 20 & 33 & 33 & $-2$ & $-1$ & $-4$ & $-2$ & $-2$ & 0 & 0 & $-1$ \\
\midrule
RTX PRO 6000 & Bank mapping (standard swizzle) & 14 & 12 & 18 & 14 & 14 & 14 & 13 & 14 & 9 & 11 & 9 & 10 \\
    & Address simplification$^\dagger$ & 10 & 9 & 10 & 10 & 10 & 10 & 8 & 9 & 8 & 9 & 8 & 9 \\
    & Three pipeline stages (two)$^\ddagger$ & 33 & 30 & 29 & 31 & 30 & 26 & 32 & 29 & 42 & 28 & 43 & 36 \\
    & Pinned copy interleave (none) & 7 & 6 & 8 & 7 & 7 & 6 & 7 & 7 & 3 & 5 & 3 & 4 \\
    & \quad pinning alone & 5 & 5 & 7 & 5 & 6 & 5 & 5 & 5 & 3 & 4 & 4 & 4 \\
    & Stream-K$^\S$ & 0 & $-1$ & 0 & $-1$ & 1 & 3 & 2 & 2 & $-4$ & $-2$ & $-2$ & $-3$ \\
\bottomrule
\end{tabular}
\end{table*}

\Cref{tab:app-ablation} gives the per-shape effect of each optimization from \cref{sec:kernel-banks,sec:kernel-tuning}.

On the A30, a sparse MMA reads as many activation bytes from
shared memory as a dense one but finishes in half the time, so bank conflicts lengthen every step; at 2048 tokens the bank mapping raises
tensor-core utilization from 44\% to 54\% on the A30 and from 48\% to 56\% on the RTX PRO 6000. Staging a second copy of the activation tile (each
copy shared by two blocks) takes 18--26\% longer, and takes just as long with unpermuted rows (0.70 against 0.71 of
cuSPARSELt at 2048 tokens), confirming that the overhead comes from the extra copying rather than bank conflicts.
Grouping tiles by eight weight tile rows (\cref{sec:kernel-tuning}) gains up to 18\% on the gate and up projections ($M = 11008$), whose 43 weight tile rows otherwise exceed the 24\,MB L2 cache (about 50\,MB with metadata) in a single wave.

On the RTX PRO 6000, switching from the A30's $256 \times 128$ tile (eight warps) to cuSPARSELt's $128 \times 128$ tile (four warps) and fp16 output increased the number of tiles per projection (2.7 instead of 1.4 waves on an attention projection at 2048 tokens), but reduced the per-SM throughput by about 10\% because each warp scheduler has only one warp.
In the initial port, the main loop compiled to 388 instructions per step for 64 MMAs, 215 of them integer and address arithmetic. Hoisting per-thread shared-memory addresses out of the loop, advancing DRAM pointers by constant strides, and folding stage and bank-mapping offsets into compile-time constants (\emph{address simplification}) cut the loop to 245 instructions (72 integer and address instructions), reducing executed instructions by 35\% and speeding up the layer by 9--10\%.
Because the 128\,MB L2 cache holds each projection's weights and activations (93--97\% L2 hit rate), the RTX PRO 6000 kernel does not need grouped tile ordering.

\subsection{The Copy Pipeline}
\label{app:kernel-pipeline}

\begin{figure*}[t]
  \centering
  \includegraphics[width=\textwidth,trim={0 12bp 0 0},clip]{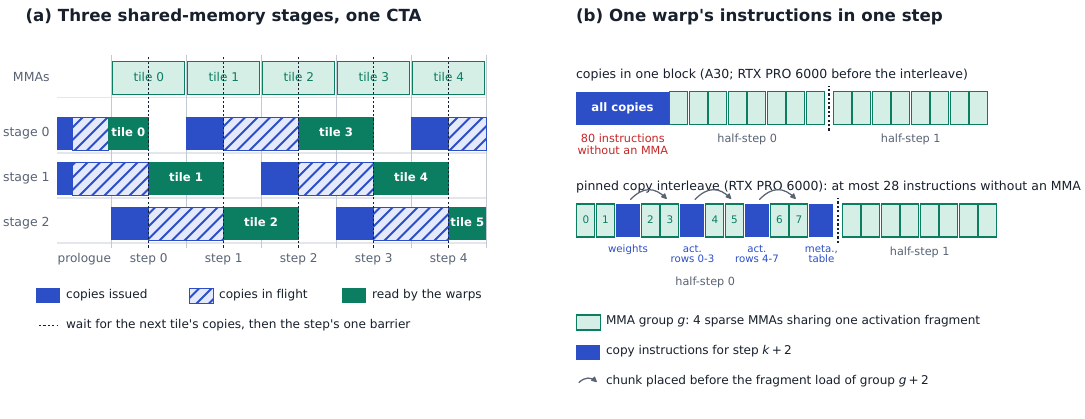}
  \caption{The copy pipeline of both prefill kernels. (a) Each stage of shared memory holds one step's weights,
  metadata, permutation table and activation tile. (b) Where one warp issues its copies within a step; not to
  scale.}
  \label{fig:app-pipeline}
\end{figure*}

\paragraph{Schedule.} Each CTA keeps three stages in shared memory, each holding one step's weights, metadata,
permutation table and activation tile (\cref{fig:app-pipeline}a). Before the loop, the CTA copies tiles 0 and 1.
Step $k$ computes tile $k$ from stage $k \bmod 3$ and issues the asynchronous copies of tile $k+2$ into stage
$(k+2) \bmod 3$, which held tile $k-1$. A step covers one slice of $L = 64$ input channels in two \emph{half-steps} of 32 channels,
the depth of one sparse MMA, and has one barrier, between its two half-steps. Before it, the warps load
from shared memory everything step $k$ still needs: the activation fragments of both half-steps and the weights and
metadata of the second. At the barrier, each thread first waits until its own copies of tile $k+1$ have landed; after
it, the warps read tile $k+1$'s permutation table and the weights and metadata of its first half-step, while the
second half-step's MMAs run from registers. The one barrier thus does two jobs: it makes tile $k+1$ visible to every
warp, and it guarantees that no warp still reads stage $k \bmod 3$, which step $k+1$ overwrites with tile $k+3$.
Each copy has about one step to land before a warp needs it. Both kernels use this schedule; they differ only in where
a warp issues its copies (\cref{fig:app-pipeline}b).

\paragraph{Depth.} A stage takes 34.5\,KiB on the A30 (256 weight rows) and 25.3\,KiB on the RTX PRO 6000 (128 rows),
so three stages take 104 and 76\,KiB, and one CTA runs per SM on both GPUs. With
two stages, the copies of tile $k+1$ would be issued in step $k$ and needed at its barrier, about half a step later;
on the RTX PRO 6000 this takes 29--36\% longer (\cref{tab:app-ablation}), and a fourth stage does not fit in shared memory. Three
stages is also the depth of cuSPARSELt's kernel for this tile on that GPU.

\paragraph{Interleaving the copies with the MMAs.} At each step every warp issues 14 asynchronous copy instructions for tile $k+2$. The A30 kernel issues them in one block at the top of the step, while the second warp on each scheduler issues MMAs. On the RTX PRO 6000, issuing them together left the tensor cores idle for up to 80 instructions (against at most 15 in cuSPARSELt). A warp's 64 sparse MMAs per step form two half-steps of eight groups of four MMAs, each group sharing one activation fragment. Splitting the copies into four chunks after groups 1, 3, 5 and 7 of the first half-step and pinning each chunk before the \texttt{ldmatrix} of group $g+2$ (\cref{fig:app-pipeline}b, \cref{sec:kernel-tuning}) shortens the longest gap without an MMA from 80 to 28 instructions and raises tensor-pipe utilization from 59\% to 63\% (cuSPARSELt: 67\%). Splitting into eight chunks gains only 2--4\% because the compiler pads each group of copies with three no-op shared-memory loads, nearly doubling stalls on the memory-instruction queue.

\subsection{Stream-K and Split-K}
\label{app:kernel-splitk}

When a shape has more tiles than SMs ($S = 56$ on the A30) and the last wave is partial, the A30 kernel spreads the remaining work over all $S$ SMs using one of two schedules (\cref{sec:kernel-tuning}):
\begin{itemize}
\item \textbf{Stream-K} \citep{osama2023streamk}, for $K = 4096$ (attention, gate and up). All tiles except those of
  the last full wave and the partial one run one CTA per tile. The $K$ steps of the remaining tiles are divided evenly
  among $S$ CTAs, each taking a contiguous range at least one tile long, so that each tile is split between at most
  two CTAs. A CTA whose range begins inside a tile computes that tile's last steps first, writes its partial sums to
  the buffer and sets a flag; the CTA that began the tile reaches it at the end of its own range, waits for the flag,
  adds the sums and writes the output. These $S$ CTAs have the lowest CTA indices, so the GPU schedules them first,
  one per SM, and all are resident while they wait.
\item \textbf{Split-K for the remaining tiles}, for $K = 11008$ (down). Full waves run one CTA per tile. Each of the
  $r$ remaining tiles is split into $\min(\lfloor S / r \rfloor, K/256)$ equal ranges of $K$ steps, so that no range is
  shorter than four steps; the ranges run in parallel, and the last CTA to finish a tile adds the partial sums in a
  fixed order, so the result is deterministic.
\end{itemize}
Long $K$ favors split-K. In split-K, the CTAs that work on the same range of different tiles start at the same $K$
offset and move through $K$ together, as CTAs with one tile each do, so a wave shares weight and activation slices in
L2. Stream-K's CTAs start at different offsets and lose this reuse, whereas with smaller $K$ each split-K range has fewer steps to amortize filling the pipeline and adding the partial sums.

At 512 tokens the two schedules gain 52\% on the attention projections, 33\% on the down projection and 20\% on gate
and up (\cref{tab:app-ablation}). From 2048 tokens the last wave is a small fraction of the work and the schedules cost
0--4\% per shape: our dispatch turns them on whenever the last wave is partial, and a rule that also counted waves
would turn them off there. Below one wave (128 tokens) neither applies.

The RTX PRO 6000 kernel has the same Stream-K schedule, but the final kernel does not use it. Combined with the copy
interleave, it needs all 255 registers and spills 8 bytes outside the loop, and the compiler then schedules the loop
differently, which costs 3--5\% per tile. The net effect on the layer is 2\% faster at 2048 tokens, where the last
wave leaves 28--68\% of the SMs idle, and 3\% slower at 8192, where it matters little (\cref{tab:app-ablation}). Without the
interleave, Stream-K gained 6\% at 2048 tokens. We have not added a dispatch that turns it on only where it gains.

\subsection{Blocks of 32 Rows}
\label{app:kernel-h32}

At $H = 32$, where each warp's 64 rows span two row blocks (\cref{sec:kernel-banks}), each activation fragment load feeds two MMAs instead of four. On the A30, Nsight Compute counts 60\% more shared-memory wavefronts per
step (activations, weights and metadata together), raising shared-memory pipe utilization from 44\% to 66\%, while with
eight blocks per tile the annealed bank mapping reaches 1.41 wavefronts per phase instead of 1.05 with four (0.80 against 0.95 of cuSPARSELt on the layer at 2048
tokens). Giving each half of the tile its own copy of the activations restores 1.05 wavefronts per phase but
runs at 0.72 of cuSPARSELt because the second copy costs more than it saves. A 32-row warp tile would cut weight and metadata traffic by about 12\%, but the CTA tile would still hold eight blocks and
their 1.41-wavefront mapping, so we did not build it.
We have not measured $H = 32$ on the RTX PRO 6000.

\subsection{Decode and 8-Bit Kernels}
\label{app:kernel-decode}
The decode kernel picks its tile per weight shape and token count from timed candidates: one, two or four 64-row
blocks per CTA (which share one staged activation slice), 16, 32 or 64 rows per warp (more rows let each activation
fragment feed more MMAs), four to eight pipeline stages, the number of $K$ splits and whether the kernel or the
consuming operation adds the partial sums. Small shapes favor one block per CTA with a deep pipeline; the large
fused shapes (q, k and v as one matrix, gate and up as another) favor four blocks per CTA at 16--32 tokens. The 8-bit
prefill kernel likewise picks a build per shape, for example a $128 \times 64$ tile with $K$ split evenly across CTAs
at 128 tokens, and three pipeline stages with two CTAs per SM from 2048 tokens. \Cref{tab:app-decode,tab:app-8bit}
give the resulting times. End to end on the RTX PRO 6000, the FP8 prefill runs
2.02--2.12$\times$ and an FP8 decode step 1.60--1.98$\times$ faster than dense fp16.

\begin{table}[H]
\centering
\caption{Linear-layer time per Llama-2-7B decode step (ms) with fused q/k/v and gate/up projections. The 8-bit kernels pad batch sizes 1--16 to 16.}
\label{tab:app-decode}
\small
\setlength{\tabcolsep}{3pt}
\begin{tabular}{llrrrr}
\toprule
& & \multicolumn{4}{c}{Tokens} \\
\cmidrule(lr){3-6}
Format & Kernel & 1 & 8 & 16 & 32 \\
\midrule
\multicolumn{6}{l}{\textit{RTX PRO 6000}} \\
fp16 & dense & 8.92 & 8.99 & 9.06 & 9.31 \\
 & cuSPARSELt & 5.56 & 5.56 & 5.55 & 5.55 \\
 & \method{} & 5.22 & 5.21 & 5.28 & 5.41 \\
\cmidrule(lr){1-6}
FP8 & cuSPARSELt & \multicolumn{3}{c}{3.88} & 3.55 \\
 & \method{} & \multicolumn{3}{c}{3.00} & 3.10 \\
\cmidrule(lr){1-6}
INT8 & cuSPARSELt & \multicolumn{3}{c}{3.28} & 3.31 \\
 & \method{} & \multicolumn{3}{c}{2.99--3.00} & 3.10 \\
\midrule
\multicolumn{6}{l}{\textit{A30}} \\
fp16 & dense & 16.74 & 16.77 & 16.94 & 17.29 \\
 & cuSPARSELt & 9.73 & 9.75 & 9.85 & 10.06 \\
 & \method{} & 9.53 & 9.55 & 9.81 & 11.05 \\
\cmidrule(lr){1-6}
INT8 & cuSPARSELt & \multicolumn{3}{c}{6.00} & 6.17 \\
 & \method{} & \multicolumn{3}{c}{5.60--5.62} & 6.08 \\
\bottomrule
\end{tabular}
\end{table}

\begin{table}[H]
\centering
\caption{8-bit prefill time (ms) for one Llama-2-7B decoder layer on the RTX PRO 6000 ($H = 64$).}
\label{tab:app-8bit}
\small
\setlength{\tabcolsep}{4pt}
\begin{tabular}{lrrrr}
\toprule
& \multicolumn{4}{c}{$N$ (tokens)} \\
\cmidrule(lr){2-5}
Kernel & 128 & 512 & 2048 & 8192 \\
\midrule
Dense FP8 & 0.162 & 0.335 & 1.106 & 4.164 \\
cuSPARSELt FP8 & 0.154 & 0.292 & 0.959 & 3.553 \\
\Method{}, FP8 & 0.127 & 0.251 & 0.819 & 3.214 \\
\midrule
Dense INT8 & 0.156 & 0.344 & 1.169 & 4.259 \\
cuSPARSELt INT8 & 0.121 & 0.234 & 0.819 & 3.067 \\
\Method{}, INT8 & 0.126 & 0.251 & 0.821 & 3.185 \\
\bottomrule
\end{tabular}
\end{table}

\subsection{Activation Layout}
\label{app:kernel-layout}
PyTorch stores a linear layer's input with one row per token ($X$ in column-major
order), whereas the \method{} kernels read $X$ in row-major order (\cref{sec:kernel-prefill}), so the forward pass transposes the activations before each linear layer and transposes its output back. With
\texttt{torch.compile}, each transpose is fused into an adjacent element-wise operation that already reads and writes the tensor, such as the RMSNorm before the projections, the rotary embedding of queries and keys, or the residual
addition after the o and down projections. In the dense model run through cuBLAS in our layout
with the same fused operations, the conversions add at most 2.6\% to the prefill time from 512 to 4096 tokens on
both GPUs, and about 4\% at 128 tokens.

\section{Baseline Verification and Zero-Shot Accuracy}

\subsection{Baseline Verification}
\label{app:baselines}
\Cref{tab:baselines} compares our Llama-2-7B baseline reruns against their
published numbers and, where measured, at sequence length 4096 (which the learned-mask papers report). Going
from 2048 to 4096 tokens scales every measured row by 0.92--0.94 and changes no ranking. ALPS's released code
calibrates on C4's validation split, which gives 9.94; we report the training-split number. RIA's code also offers a
faster heuristic for its channel permutation, which gives 10.27. On Llama-3.1-8B, PermLLM (Wanda score, $L = 64$) gives 13.59 with our calibration, against 14.03 published with 128 sequences of 1024 tokens; on Llama-2-7B,
the same change of calibration lowered PermLLM's perplexity by 0.23. ALPS gives 14.29 on Llama-3.1-8B; its paper
reports Llama-3-8B (14.82), not Llama-3.1-8B.

\begin{table}[H]
\centering
\caption{Llama-2-7B WikiText-2 perplexity under our evaluator at sequence lengths 2048 and 4096, compared with published numbers.}
\label{tab:baselines}
\small
\setlength{\tabcolsep}{2.5pt}
\begin{tabular}{lrrr}
\toprule
Method & 2048 & 4096 & Published \\
\midrule
Dense & 5.47 & 5.12 & -- \\
Wanda 2:4 & 12.11 & -- & 12.10 \\
RIA 2:4, no permutation & 11.31 & 10.65 & -- \\
SparseGPT 2:4 & 10.95 & -- & 10.94 \\
RIA 2:4 with its permutation & 10.00 & -- & 10.12 \\
ALPS 2:4 & 9.85 & -- & 9.95 $\pm$ 0.17 \\
PermLLM (RIA score, $L = 64$) & 9.57 & -- & 9.60 \\
PermLLM (Wanda score, $L = 128$) & 9.08 & -- & 9.07 \\
ProxSparse & 9.17 & 8.51 & 8.51 (4096) \\
MaskLLM & 7.34 & 6.78 & 6.78 (4096) \\
\midrule
\Method{}, $H = 64$ & 7.90 & 7.34 & \\
\bottomrule
\end{tabular}
\end{table}

\subsection{Zero-Shot Accuracy}
\label{app:zeroshot}
\begin{table*}[t]
  \centering
  \caption{Per-task zero-shot accuracy (\%) for the models in \cref{tab:main} (HS is HellaSwag and OBQA is OpenBookQA).}
  \label{tab:zeroshot}
  \small
  \setlength{\tabcolsep}{4pt}
  \begin{tabular}{lrrrrrrrrrr}
  \toprule
  & \multicolumn{5}{c}{Llama-2-7B} & \multicolumn{5}{c}{Llama-3.1-8B} \\
  \cmidrule(lr){2-6}\cmidrule(lr){7-11}
  Method & HS & ARC-E & ARC-C & OBQA & Mean & HS & ARC-E & ARC-C & OBQA & Mean \\
  \midrule
  \multicolumn{11}{l}{\emph{No fine-tuning}} \\
  Dense & 57.16 & 76.30 & 43.43 & 31.40 & 52.07 & 60.04 & 81.48 & 51.11 & 33.40 & 56.51 \\
  RIA, 50\% unstructured & 52.16 & 71.46 & 38.31 & 28.20 & 47.53 & 52.29 & 71.51 & 40.87 & 28.00 & 48.17 \\
  Wanda 2:4 & 41.30 & 61.74 & 29.86 & 24.40 & 39.33 & 38.20 & 58.04 & 27.13 & 19.60 & 35.74 \\
  SparseGPT 2:4 & 43.64 & 64.06 & 31.83 & 23.80 & 40.83 & 43.51 & 63.59 & 31.91 & 22.60 & 40.40 \\
  ALPS 2:4 & 45.87 & 65.87 & 32.42 & 26.60 & 42.69 & 46.18 & 64.81 & 32.08 & 24.60 & 41.92 \\
  RIA 2:4 & 43.91 & 64.65 & 31.31 & 25.40 & 41.32 & 40.25 & 63.01 & 30.46 & 22.20 & 38.98 \\
  PermLLM & 46.39 & 64.65 & 29.44 & 26.20 & 41.67 & 45.03 & 62.50 & 31.23 & 22.20 & 40.24 \\
  MaskLLM & 51.14 & 69.57 & 35.58 & 26.80 & 45.77 & 54.06 & 73.19 & 40.10 & 28.60 & 48.99 \\
Our pruning metric & 45.22 & 65.40 & 32.51 & 24.20 & 41.83 & 40.19 & 58.84 & 26.79 & 20.00 & 36.46 \\
  \Method{}, $H = 128$ & 48.98 & 67.05 & 34.73 & 27.80 & 44.64 & 45.70 & 66.62 & 33.28 & 24.40 & 42.50 \\
  \Method{}, $H = 64$ & 50.40 & 68.18 & 36.69 & 27.60 & 45.72 & 46.78 & 68.43 & 35.15 & 24.80 & 43.79 \\
  \Method{}, $H = 32$ & 51.64 & 69.61 & 37.12 & 28.20 & 46.64 & 48.56 & 68.48 & 36.43 & 24.80 & 44.57 \\
  \midrule
  \multicolumn{11}{l}{\emph{Fine-tuned}} \\
  RIA, 50\% unstructured & 54.77 & 73.78 & 41.64 & 29.40 & 49.90 & 57.31 & 78.32 & 48.12 & 31.40 & 53.79 \\
  PermLLM & 52.49 & 71.00 & 37.29 & 28.60 & 47.34 & 54.18 & 74.07 & 43.52 & 30.60 & 50.59 \\
  MaskLLM & 52.37 & 71.09 & 38.40 & 26.60 & 47.11 & 54.84 & 74.07 & 41.30 & 28.20 & 49.60 \\
  \Method{}, $H = 64$ & 53.76 & 72.05 & 38.57 & 28.20 & 48.15 & 55.52 & 75.84 & 44.37 & 30.40 & 51.53 \\
  \bottomrule
  \end{tabular}
\end{table*}

For the four multiple-choice tasks in \cref{sec:eval-setup} (10,042 validation questions on HellaSwag~\citep{zellers2019hellaswag}, 2,376 and 1,172 test questions on ARC-Easy and ARC-Challenge~\citep{clark2018arc}, and 500 test questions on OpenBookQA~\citep{mihaylov2018openbookqa}), we evaluate with the Language Model Evaluation Harness~\citep{gao2024evalharness} (version 0.4.13) in fp16. Following Wanda~\citep{sun2024wanda}, PermLLM~\citep{zou2025permllm}, MaskLLM~\citep{fang2024maskllm} and ProxSparse~\citep{liu2025proxsparse}, the model selects the choice with the highest unnormalized log-likelihood. No beginning-of-sequence token precedes
the question, as in the released evaluation code of RIA and PermLLM; adding one raises the dense models' mean by 0.15
(Llama-2-7B) and 0.78 points (Llama-3.1-8B). Our dense scores match PermLLM's published ones~\citep{zou2025permllm} within 0.2 points on every
task, and the 95\% confidence interval of the difference in the four-task mean between two models is about $\pm1$ point.

\section{Fine-Tuning Details}
\label{app:ft}
\paragraph{Recipe.} \Cref{tab:app-ft} lists the fine-tuning hyperparameters. Each run starts from the dense
values of the kept weights, reading 2048-token C4 sequences in one fixed random order shared
by all runs. Llama-3.1-8B uses micro-batches of 2 instead of 4 sequences because of its larger vocabulary, with the
same total tokens per step. Training for 200M tokens on Llama-2-7B takes about 15 hours on one RTX PRO 6000.

\begin{table}[H]
\centering
\caption{Fine-tuning recipe, the same for every mask.}
\label{tab:app-ft}
\small
\setlength{\tabcolsep}{3pt}
\begin{tabular}{p{0.3\linewidth}p{0.64\linewidth}}
\toprule
Loss & KL divergence from the dense model's next-token distribution, temperature 1, every position \\
Trained & kept weights of the pruned projections; normalization weights \\
Frozen & embeddings and output head; pruned weights stay zero \\
Tokens per step & 65,536 (32 sequences of 2048) \\
Optimizer & AdamW, $\beta = (0.9, 0.95)$, no weight decay, gradient clipping at 1.0 \\
Schedule & 15 warmup steps, then constant \\
Learning rate & $3 \times 10^{-5}$ (Llama-2-7B), $10^{-5}$ (Llama-3.1-8B) \\
Precision & bf16 compute, fp32 master weights; evaluation in fp16 \\
Budget & 200M tokens \\
\bottomrule
\end{tabular}
\end{table}

\paragraph{Checkpoints.} On the 10M-token learning-rate sweep (\cref{sec:eval-ft}), $3 \times 10^{-5}$ won on Llama-2-7B and $10^{-5}$ on Llama-3.1-8B across all masks (MaskLLM slightly preferred $10^{-5}$ at 10M tokens on Llama-2-7B, but $3 \times 10^{-5}$ was better on both validation sets by 100M tokens). \Cref{tab:app-ft-curves} gives the WikiText-2 test perplexity at every evaluated checkpoint. MaskLLM improves the least at every learning rate tested ($3 \times 10^{-6}$ to $3 \times 10^{-5}$), likely because its mask was trained specifically for the frozen pretrained weights.

\begin{table*}[t]
\centering
\caption{WikiText-2 perplexity across fine-tuning checkpoints (in millions of tokens, where 0 is without fine-tuning).}
\label{tab:app-ft-curves}
\small
\setlength{\tabcolsep}{5pt}
\begin{tabular}{llrrrrrrrr}
\toprule
Model & Mask & 0 & 2.5 & 5 & 10 & 20 & 50 & 100 & 200 \\
\midrule
Llama-2-7B & \Method{}, $H = 64$ & 7.90 & 6.99 & 6.90 & 6.84 & 6.74 & 6.74 & 6.66 & 6.56 \\
 & PermLLM & 9.08 & 7.58 & 7.45 & 7.36 & 7.25 & 7.17 & 7.04 & 6.93 \\
 & MaskLLM & 7.34 & 7.33 & 7.30 & 7.32 & 7.30 & 7.22 & 7.09 & 7.03 \\
 & RIA, 50\% unstructured & 6.81 & 6.40 & 6.36 & 6.34 & 6.27 & 6.28 & 6.27 & 6.20 \\
\midrule
Llama-3.1-8B & \Method{}, $H = 64$ & 12.92 & 9.45 & 9.22 & 9.02 & 8.86 & 8.63 & 8.45 & 8.29 \\
 & PermLLM & 13.59 & 10.63 & 10.32 & 10.00 & 9.77 & 9.41 & 9.15 & 8.91 \\
 & MaskLLM & 9.17 & 9.19 & 9.13 & 9.07 & 9.06 & 8.99 & 8.92 & 8.80 \\
 & RIA, 50\% unstructured & 9.44 & 8.22 & 8.13 & 8.01 & 7.95 & 7.83 & 7.72 & 7.64 \\
\bottomrule
\end{tabular}
\end{table*}